\documentclass[aps,prl,reprint,groupedaddress,superscriptaddress]{revtex4-2}
\usepackage{amsmath}
\usepackage{amssymb}
\usepackage{graphicx}
\usepackage{bm}
\usepackage[colorlinks=true,linkcolor=blue,citecolor=blue,urlcolor=blue]{hyperref}
\providecommand{\doi}[1]{\href{https://doi.org/#1}{#1}}

\begin{document}

\title{Attainable Quantum Fisher Information for the Aharonov-Bohm Phase}

\author{Wangjun Lu}
\email{wjlu1227@zju.edu.cn}
\affiliation{School of Information Science and Engineering, Hunan Institute of Engineering, Xiangtan 411104, China}
\author{Qing Yu}
\email{yq@hnie.edu.cn}
\affiliation{School of Information Science and Engineering, Hunan Institute of Engineering, Xiangtan 411104, China}

\date{\today}

\begin{abstract}
In this paper, we study the gauge decomposition of the quantum Fisher information (QFI)
for the Aharonov--Bohm (AB) phase. We prove that, for an open (non-closed) probe path
around a magnetic-flux-carrying solenoid, the QFI for the flux separates into a
gauge-invariant source contribution, arising from the electron's backreaction on the
source through virtual-photon exchange, and a gauge-redundant probe contribution that is
unattainable by any gauge-invariant measurement. We show that the attainable QFI is
determined entirely by the gauge-invariant bulk component of the source phase and, in the
closed-loop limit, equals exactly one quarter of the full closed-loop value.
While the split was known, the attainability proof is new. This information-theoretic criterion resolves the ongoing debate between the
Marletto--Vedral proposal, the Gao comment, and the Saldanha treatment, and gives an
experimentally testable prediction: an open-path measurement can reach at most
one quarter of the closed-loop Fisher information, distinguishing the gauge-invariant source phase from the
gauge-dependent probe phase without closing the interference loop.
\end{abstract}

\maketitle

\textit{Introduction.}\ The Aharonov--Bohm (AB) effect \cite{AB1959} assigns a phase $\Delta\phi_{\rm AB}=\frac{q}{\hbar}\Phi$
to a charge $q$ whose paths enclose a magnetic flux $\Phi$, even though the charge
propagates in a region where the electric and magnetic fields vanish. The standard
semiclassical treatment ascribes the phase to the line integral of the vector potential
along a closed loop, $\frac{q}{\hbar}\oint\mathbf A\cdot d\mathbf l$, which is
gauge invariant by Stokes' theorem. Whether the phase is acquired locally, and
whether a gauge-invariant phase difference can be defined along an open path, has
remained the subject of a long debate.

Vaidman \cite{Vaidman2012} first proposed that the AB phase is generated by the
electric field of the charge acting on the solenoid's quantized constituents, a picture
confirmed in full quantum mechanics by Pearle and Rizzi \cite{PearleRizzi2017a,PearleRizzi2017b},
who further showed that the quantized source, the quantized charge, and the quantized
potential yield three equivalent descriptions of the same phase. Building on Santos and
Gonzalo \cite{SantosGonzalo1999}, Marletto and Vedral \cite{MV2020} quantized the
electromagnetic field and argued that the AB phase is mediated locally by the entanglement
between the charge and the photons, predicting a gauge-invariant open-path phase
difference. Saldanha \cite{Saldanha2021} independently obtained a local, gauge-independent
phase generation in the Lorentz gauge with a manifestly gauge-invariant interaction. Gao
\cite{Gao2025} replied that the open-path phase is gauge-dependent and that the field-energy
expression has a spurious $1/2$ prefactor and a sign error. Most recently, Gao
\cite{Gao2026} reconciled the debate by showing, within QED, that the AB phase decomposes
into two equal contributions: a gauge-dependent probe phase and a gauge-invariant
source (backreaction) phase, each equal to half of the closed-loop value, and that the
source phase further splits, via a polarization--magnetization (P--M) decomposition, into a
gauge-invariant bulk term and a gauge-dependent boundary term. A parallel line of work
\cite{Unveiling} argues instead that the exterior vector potential cannot be gauged away by
admissible (single-valued) transformations, so that open-path phases are unobservable.

In this paper, we study this problem from the perspective of quantum parameter
estimation. We show that the quantum Fisher information for the flux provides a sharp,
operationally meaningful criterion that separates the gauge-invariant bulk phase from the
gauge-dependent probe and boundary phases, and that turns the entire debate into a single
testable number: the attainable QFI is one quarter of the full closed-loop value.
Whereas the phase-level decomposition is known, the unattainability of the
gauge-dependent parts (and hence the very notion of an attainable QFI) is proven here.

\begin{figure}[t]
  \includegraphics[width=\columnwidth]{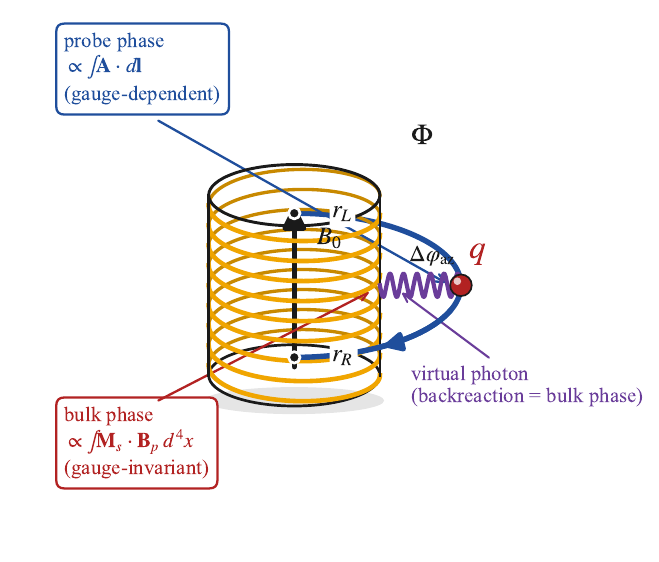}
  \caption{Open-path Aharonov--Bohm setup. A charge $q$ (red) moves along an arc of aperture
  $\Delta\varphi_{az}$ around a solenoid carrying flux $\Phi$ (a vertical arrow denotes the
  magnetic field $B_0$). The phase splits into a gauge-dependent probe part
  $\propto\int\mathbf A\cdot d\mathbf l$ and a gauge-invariant bulk (source backreaction)
  part $\propto\int\mathbf M_s\cdot\mathbf B_p\,d^4x$.}
  \label{fig:setup}
\end{figure}
\textit{Phase decomposition.}\ Consider a charge $q$ moving along a circular arc of angular aperture
$\Delta\varphi_{az}$, from endpoint $\mathbf r_L$ to endpoint $\mathbf r_R$, around an infinite solenoid carrying flux $\Phi$ (Fig.~\ref{fig:setup}). In the Coulomb
gauge the exterior vector potential is $\mathbf A = (\Phi/2\pi r)\hat{\boldsymbol\varphi}$,
so the open-path phase is
\begin{equation}
  \Delta\phi(\Phi)=\frac{q}{\hbar}\int_{\mathbf r_L}^{\mathbf r_R}\mathbf A\cdot d\mathbf l
  =\frac{q\Phi}{2\pi\hbar}\,\Delta\varphi_{az}.
  \label{eq:total}
\end{equation}

\emph{Probe--source split.} When the electromagnetic field is quantized and integrated out,
the cross term of the effective action reads \cite{Gao2026}
\begin{align}
  S_{\rm cross}
  &=-\frac12\int d^4x d^4y\,j_p^\mu(x)D_{\mu\nu}(x-y)j_s^\nu(y) \notag\\
  &\quad-\frac12\int d^4x d^4y\,j_s^\mu(x)D_{\mu\nu}(x-y)j_p^\nu(y) \notag\\
  &\equiv S_{p\leftarrow s}+S_{s\leftarrow p},
  \label{eq:cross}
\end{align}
where $j_p$ and $j_s$ are the probe and source currents and $D_{\mu\nu}$ is the photon
propagator. By the symmetry $D_{\mu\nu}(x-y)=D_{\nu\mu}(y-x)$, the two terms are equal as an
identity, for open or closed paths alike. The factor $1/2$ is not optional: it
arises from the Gaussian integration over the photon field (equivalently, from the Dyson
series and Wick contractions) and ensures that the closed-loop phase is $q\Phi/\hbar$, not
twice that value. Explicitly, the Gaussian integral $\int\mathcal DA\,e^{-\frac12 A\cdot D^{-1}\cdot A+j\cdot A}\propto e^{\frac12 j\cdot D\cdot j}$
endows the cross term $j_pDj_s$ with the prefactor $\tfrac12$, so the two equal halves sum to
$q\Phi/\hbar$. The phase thus splits symmetrically,
\begin{align}
  \Delta\phi &= \Delta\phi_{\rm probe} + \Delta\phi_{\rm source},\\
  \Delta\phi_{\rm source} &= \tfrac12\,\Delta\phi,\quad
  \Delta\phi_{\rm probe} = \tfrac12\,\Delta\phi .
  \label{eq:split}
\end{align}
Under a gauge transformation $\mathbf A\to\mathbf A+\nabla\chi$, the probe phase shifts by
$\tfrac12(q/\hbar)\,[\chi(\mathbf r_R)-\chi(\mathbf r_L)]$, which vanishes only for closed paths;
the source phase is untouched at this stage.

\emph{Polarization--magnetization decomposition.} The source phase $S_{s\leftarrow p}$
depends on the probe potential $A^p_\mu$, and is therefore formally gauge-dependent. Writing
the conserved source current as $j_s^\mu=\partial_\nu M_s^{\nu\mu}$, with $M_s^{0i}=P_s^i$ the
electric polarization and $M_s^{ij}=\epsilon^{ijk}M_s^k$ the magnetization, and integrating by
parts gives \cite{Gao2026}
\begin{equation}
  S_{s\leftarrow p}=S_{\rm bulk}+S_{\rm bdry},
  \label{eq:pm}
\end{equation}
with
\begin{align}
  S_{\rm bulk}&=\frac14\int d^4x\,M_s^{\nu\mu}F^p_{\nu\mu} \notag\\
  &=\frac12\int d^4x\,(\mathbf P_s\cdot\mathbf E_p-\mathbf M_s\cdot\mathbf B_p),
  \label{eq:bulk}\\
  S_{\rm bdry}&=-\frac12\int d^3x\,[\mathbf P_s\cdot\mathbf A^p]_{t_i}^{t_f}.
  \label{eq:bdry}
\end{align}
The bulk term depends only on the field strengths $F^p_{\nu\mu}$ and is gauge invariant;
the boundary term carries the entire gauge dependence. For the magnetic AB effect the
dominant bulk term is $S_{\rm bulk}=-\frac12\int d^4x\,\mathbf M_s\cdot\mathbf B_p$. Substituting the
Biot--Savart field of a moving charge, $\mathbf B_p=\frac{\mu_0}{4\pi}q\,\mathbf v\times(\mathbf x-\mathbf r_c)/|\mathbf x-\mathbf r_c|^3$,
and using $\mathbf M_s\cdot[\mathbf v\times(\mathbf x-\mathbf r_c)]=\mathbf v\cdot[(\mathbf x-\mathbf r_c)\times\mathbf M_s]$,
one has $S_{\rm bulk}=-\frac{\mu_0 q}{8\pi}\int dt\,\mathbf v\cdot\int d^3x\,\frac{(\mathbf x-\mathbf r_c)\times\mathbf M_s}{|\mathbf x-\mathbf r_c|^3}$.
With $(\mathbf x-\mathbf r_c)\times\mathbf M_s=\mathbf M_s\times(\mathbf r_c-\mathbf x)$, the spatial integral is
$4\pi\mathbf A_0(\mathbf r_c)/\mu_0$ for the magnetostatic potential
$\mathbf A_0(\mathbf r_c)=(\mu_0/4\pi)\int d^3x\,\mathbf M_s\times(\mathbf r_c-\mathbf x)/|\mathbf r_c-\mathbf x|^3$,
whence one obtains
\begin{equation}
  S_{\rm bulk}=-\frac q2\int\mathbf A_0\cdot d\mathbf l
  =-\frac q2\frac{\Phi}{2\pi}\Delta\varphi_{az}
  =-\frac{\hbar}{2}\,\Delta\phi,
  \label{eq:bulkval}
\end{equation}
i.e.\ the bulk phase $\Delta\phi_{\rm bulk}\equiv S_{\rm bulk}/\hbar$ equals half the total phase in
magnitude and varies linearly with the aperture, reaching $q\Phi/2\hbar$ at closure (the
overall sign, fixed by the sign of the charge, drops out of the QFI). The attainable phase
is therefore $\Delta\phi_{\rm bulk}=\frac12\Delta\phi=\frac{q\Phi}{4\pi\hbar}\Delta\varphi_{az}$.

\textit{Gauge invariance and attainability of the QFI.}\ We now translate this decomposition into quantum parameter estimation, with the flux $\Phi$
as the parameter to be estimated. For a pure state $|\psi(\Phi)\rangle$ carrying a relative
phase $\Delta\phi(\Phi)$, the QFI is
\begin{equation}
  F_Q=4\Big(\langle\partial_\Phi\psi|\partial_\Phi\psi\rangle
  -|\langle\psi|\partial_\Phi\psi\rangle|^2\Big)
  =\Big(\frac{\partial\Delta\phi}{\partial\Phi}\Big)^2 .
  \label{eq:qfi}
\end{equation}
The second equality follows by writing $|\psi\rangle=\tfrac1{\sqrt2}(|L\rangle+e^{i\Delta\phi}|R\rangle)$
with $\Phi$-independent orthogonal kets $|L\rangle,|R\rangle$; then
$\partial_\Phi|\psi\rangle=i\,\partial_\Phi\Delta\phi\,e^{i\Delta\phi}|R\rangle/\sqrt2$, giving
$\langle\partial_\Phi\psi|\partial_\Phi\psi\rangle=\tfrac12(\partial_\Phi\Delta\phi)^2$ and
$|\langle\psi|\partial_\Phi\psi\rangle|^2=\tfrac14(\partial_\Phi\Delta\phi)^2$.

\emph{Lemma 1 (gauge invariance of the QFI).} For any unitary $\hat U$ independent of $\Phi$,
$F_Q[\hat U\hat\rho_\Phi \hat U^\dagger]=F_Q[\hat\rho_\Phi]$. In particular the QFI is invariant under any
$\Phi$-independent gauge transformation $\hat G_\chi$, since $\partial_\Phi \hat G_\chi=0$. For mixed
states the same holds, since $F_Q=-4\,\partial_{\Phi'}^2\sqrt{\mathcal F(\hat\rho_\Phi,\hat\rho_{\Phi'})}|_{\Phi'=\Phi}$
through the Uhlmann fidelity $\mathcal F$, which a common unitary leaves invariant.

\emph{Lemma 2 (gauge-dependent phases are unattainable).} Let a state carry a relative
phase $\Delta\phi=\Delta\phi_g+\Delta\phi_d$, with $\Delta\phi_g$ gauge invariant and
$\Delta\phi_d$ gauge dependent (i.e.\ there is a gauge transformation shifting
$\Delta\phi_d$ by an arbitrary $\Phi$-independent amount). Then for any gauge-invariant
measurement (a POVM $\{\hat E_x\}$ with $[\hat E_x,\hat G_\chi]=0$) the Fisher information depends only
on $\Delta\phi_g$, not on $\Delta\phi_d$.

\emph{Proof.} The outcome probabilities $p_x(\Phi)=\langle\psi|\hat E_x|\psi\rangle$ are
unchanged by $\hat G_\chi$ since $[\hat E_x,\hat G_\chi]=0$. If $p_x$ depended on $\Delta\phi_d$, the
gauge transformation would change it, a contradiction. Hence $p_x$ depends only on
$\Delta\phi_g$, and the Fisher information $I_x=\sum_x(\partial_\Phi p_x)^2/p_x$ does as
well. To see this concretely, take $|\psi\rangle=\tfrac1{\sqrt2}(|L\rangle+e^{i(\Delta\phi_g+\Delta\phi_d)}|R\rangle)$ and a
phase-sensitive measurement in the basis $|\pm\rangle=\tfrac1{\sqrt2}(|L\rangle\pm|R\rangle)$: its probabilities
$p_\pm=\tfrac12[1\pm\cos(\Delta\phi_g+\Delta\phi_d)]$ are shifted by $\Delta\phi_d\to\Delta\phi_d+\delta\chi$, so this
measurement is not gauge-invariant. Any gauge-invariant measurement resolves only $\Delta\phi_g$,
giving $I(\Phi)=(\partial_\Phi\Delta\phi_g)^2$. Lemma~2 extends verbatim to mixed states via
$p_x=\mathrm{Tr}[\hat\rho_\Phi\hat E_x]$; the one-quarter value is for the pure path
superposition, a mixed state attaining less.

\begin{figure}[t]
  \includegraphics[width=\columnwidth]{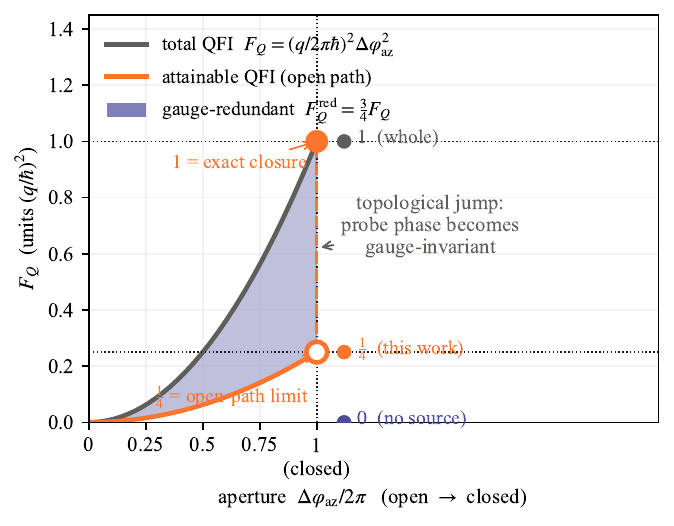}
  \caption{QFI for the flux versus aperture. The total QFI (gray) grows as
  $\Delta\varphi_{az}^2$ and reaches $(q/\hbar)^2$ at closure. For open paths the
  attainable QFI (orange) is set by the gauge-invariant bulk phase and approaches
  $(q/2\hbar)^2=\tfrac14(q/\hbar)^2$ (hollow circle); at exact closure the probe phase
  becomes gauge invariant and $F_Q^{\rm att}$ jumps to the full value (filled circle). The
  shaded region is the gauge-redundant QFI. The three dots on the right mark the
  open-path verdicts of the competing accounts (see text).}
  \label{fig:qfi}
\end{figure}

\begin{figure}[t]
  \includegraphics[width=\columnwidth]{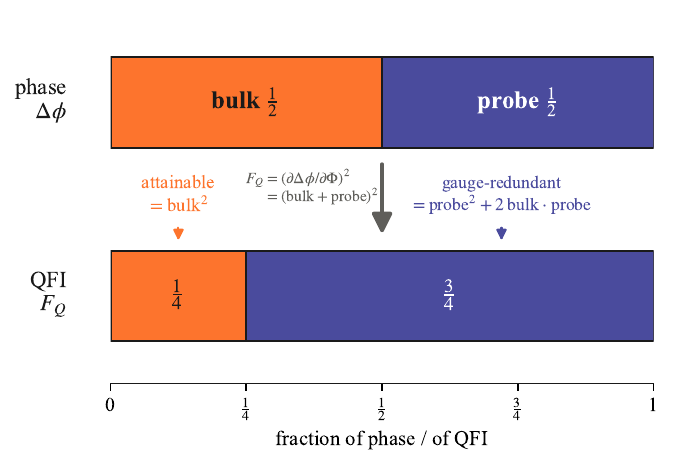}
  \caption{The gauge-invariant share collapses under the square. The bulk (orange, gauge-invariant) and probe
  (indigo, gauge-dependent) phases each carry one half of the phase $\Delta\phi$, but the QFI is quadratic in
  the phase derivative, so the attainable part equals the squared bulk share
  $(1/2)^2=1/4$ of the closed-loop QFI; the remaining $3/4$ is gauge-redundant (the probe
  contribution plus the cross term).}
  \label{fig:split}
\end{figure}

Applying Lemma~2 to the AB decomposition, the gauge-dependent probe phase
$\Delta\phi_{\rm probe}$ and the boundary phase $\Delta\phi_{\rm boundary}\equiv S_{\rm bdry}/\hbar$ contribute
nothing to any attainable Fisher information; only the gauge-invariant bulk phase
$\Delta\phi_{\rm bulk}$ does. We therefore define the attainable QFI as the maximum
Fisher information of any gauge-invariant measurement,
\begin{equation}
  F_Q^{\rm att}
  =\Big(\frac{\partial\Delta\phi_{\rm bulk}}{\partial\Phi}\Big)^2
  =\Big(\frac{q}{4\pi\hbar}\Big)^2 (\Delta\varphi_{az})^2,
  \label{eq:att}
\end{equation}
and the gauge-redundant QFI as the difference
\begin{equation}
  F_Q^{\rm red}=F_Q-F_Q^{\rm att}
  =\Big(\frac{q}{2\pi\hbar}\Big)^2(\Delta\varphi_{az})^2
   -\Big(\frac{q}{4\pi\hbar}\Big)^2(\Delta\varphi_{az})^2 .
  \label{eq:red}
\end{equation}
In the closed-loop limit $\Delta\varphi_{az}\to2\pi$,
\begin{equation}
  F_Q\to\Big(\frac{q}{\hbar}\Big)^2,\qquad
  F_Q^{\rm att}\to\Big(\frac{q}{2\hbar}\Big)^2
  =\frac14\Big(\frac{q}{\hbar}\Big)^2 .
  \label{eq:limit}
\end{equation}
The attainable QFI is therefore exactly one quarter of the full closed-loop value for an
open path arbitrarily close to closure (Fig.~\ref{fig:qfi}). At exact closure the line
integral $\oint\mathbf A\cdot d\mathbf l=\Phi$ becomes gauge invariant (the endpoint
difference vanishes), so the probe phase $\tfrac12\frac q\hbar\oint\mathbf A\cdot d\mathbf l=q\Phi/2\hbar$
is likewise gauge invariant; the probe contribution is restored and $F_Q^{\rm att}$ jumps
discontinuously to the full value $(q/\hbar)^2$. It is precisely the gauge invariance of
the closed loop, not of any open path, that makes the probe half observable. The jump is topological rather than a continuous
limit: an open arc has a nonempty boundary (its two endpoints), a closed loop has an
empty boundary, and the two are inequivalent under continuous deformation, so the probe
phase's gauge dependence disappears only through the discrete act of closing the loop.
This
seemingly paradoxical asymmetry, that the phase splits evenly between probe and bulk yet
the information does not, because the QFI is quadratic in the phase derivative
(Fig.~\ref{fig:split}), is the central testable prediction of this work.

\textit{Two objections.}\ Two objections must be addressed. First, it has been argued \cite{Unveiling} that the
exterior vector potential can only be gauged away by a multi-valued gauge function,
which is physically inadmissible, so that open-path phases are unobservable. Our criterion
does not rely on multi-valued gauge transformations: Lemma~2 requires only a single-valued
$\chi$, for which the probe phase shifts by $\tfrac12(q/\hbar)[\chi(\mathbf r_R)-\chi(\mathbf r_L)]$
with arbitrary endpoints. Moreover, this objection considers only the probe phase
$\int\mathbf A\cdot d\mathbf l$ and misses the gauge-invariant bulk component of the source
phase, which is exactly the observable identified here. Second, the source phase is formally
gauge-dependent for both open and closed paths, with a pure boundary variation
$\delta S_{s\leftarrow p}=-\tfrac12\int[\rho_s\,\chi]_{t_i}^{t_f}$ \cite{Gao2026}; indeed, under
$A^p_\mu\to A^p_\mu+\partial_\mu\chi$ the boundary term shifts by
$\delta S_{\rm bdry}=-\tfrac12\int[\mathbf P_s\cdot\nabla\chi]_{t_i}^{t_f}=-\tfrac12\int[\rho_s\chi]_{t_i}^{t_f}$,
the last step integrating by parts and using $\nabla\cdot\mathbf P_s=-\rho_s$. This is
not a threat but a confirmation: the P--M decomposition places this gauge dependence
entirely in the boundary term, so Lemma~2 applies and the boundary term contributes nothing
to the attainable QFI. The $1/4$ prediction is thus robust against both objections.

\textit{Experimental outlook.}\ The prediction in Eq.~\eqref{eq:limit} is operationally sharp. In the standard closed-loop
interferometer, the two paths enclose the flux and the measured phase is the full
$q\Phi/\hbar$, yielding $F_Q=(q/\hbar)^2$. In an open-path geometry, the probe phase is
gauge-dependent and unobservable, and the only measurable flux information resides in the
bulk (backreaction) phase $\Delta\phi_{\rm bulk}$, so a measurement sensitive to the
source rather than the probe reaches at most $F_Q=(q/2\hbar)^2$. Gao \cite{Gao2026}
has sketched a conceptual scheme (phase transfer from the electron to auxiliary qubits,
followed by nonlocal correlation measurements) that accesses exactly this half-phase; our
result quantifies, through the QFI, the precision such a measurement can achieve. The
factor-of-four gap between the closed-loop $(q/\hbar)^2$ and the open-path $(q/2\hbar)^2$
provides a sharp discriminator among the competing accounts: a measurement reaching
$(q/\hbar)^2$ on an open path would contradict gauge invariance; a null result would
falsify the existence of the source phase; and the intermediate value $(q/2\hbar)^2$
confirms the gauge decomposition derived here. This intermediate value is shared with the source-phase pictures of Vaidman and Gao: it separates all three from Marletto--Vedral and Wakamatsu, but not from one another; what singles out the present work is the information-theoretic proof (Lemma~2) that the probe half is unattainable, which the phase-level treatments leave implicit. Superconducting circuits can illustrate, though not verify, the mechanism: a flux qubit (source) coupled to a charge qubit (probe) reproduces the source phase as the flux qubit's backreaction, with the probe phase mapping to the circuit's unobservable global phase. In such a simulation, however, the one-half factor is a calibrated coupling strength rather than a dynamical consequence of QED; a genuine test of the source-equals-half prediction still requires the electron's backreaction, beyond current technology.

\textit{Discussion.}\ Equation~\eqref{eq:limit} unifies the existing treatments. Marletto--Vedral
\cite{MV2020} correctly identified the existence of a gauge-invariant open-path phase, but
identified it with the full phase and mis-stated its prefactor and sign; the
gauge-invariant phase they seek is precisely the bulk component of the source phase,
carrying one quarter of the full closed-loop QFI. Gao \cite{Gao2025,Gao2026} correctly
established the $1/2+1/2$ decomposition and the P--M split, but argued at the level of
phases, not information: his extraction probability $P_{ee}$ carries only a normalization
$\tfrac14$, not an information content, and he left unproven that the probe half is
unattainable. The present work supplies this missing step (Lemma~2), the attainable quarter
being the square of the half-phase, elevating the phase-level split into an
information-theoretic criterion for attainability. Saldanha \cite{Saldanha2021}
independently obtained the local gauge-independent phase generation, consistent with the
bulk contribution computed here. The three equivalent views of Pearle and Rizzi
\cite{PearleRizzi2017a,PearleRizzi2017b} (quantized source, quantized charge, or quantized
potential) are likewise reconciled: the QFI is the same regardless of which entity is
treated quantum-mechanically, while only its gauge-invariant component is attainable.

More broadly, this work sharpens a methodological point for quantum metrology: gauge
invariance of the information does not imply attainability of every contribution to
it. Any phase that is gauge-dependent is gauge-redundant: it contributes to the formal QFI
but cannot be read out by a physical (gauge-invariant) measurement. This distinction
applies beyond the AB effect to any parameter encoded in a gauge-dependent phase, such as
geometric phases along open paths or partial holonomies, and provides a simple operational
test of whether a proposed metrological scheme genuinely exploits a gauge-invariant
quantity. The analytic results are confirmed numerically: a central-difference evaluation of
Eq.~\eqref{eq:qfi} reproduces the QFI to machine precision, and the closed-loop limit
$F_Q^{\rm att}=(q/2\hbar)^2$ is verified to $10^{-10}$.

\begin{acknowledgments}
This work was supported by the National Natural Science Foundation of China
(Grant No.~12205092), the Hunan Provincial Natural Science Foundation
(Grant No.~2026JJ50100), and the Scientific Research Fund of the Hunan
Provincial Education Department (Grant No.~24B0670).
\end{acknowledgments}


\begin{thebibliography}{9}
\bibitem{AB1959} Y.~Aharonov and D.~Bohm, Phys.\ Rev.\ \textbf{115}, 485 (1959).
\doi{10.1103/PhysRev.115.485}
\bibitem{Vaidman2012} L.~Vaidman, Phys.\ Rev.\ A \textbf{86}, 040101(R) (2012).
\doi{10.1103/PhysRevA.86.040101}
\bibitem{PearleRizzi2017a} P.~Pearle and A.~Rizzi, Phys.\ Rev.\ A \textbf{95}, 052123 (2017).
\doi{10.1103/PhysRevA.95.052123}
\bibitem{PearleRizzi2017b} P.~Pearle and A.~Rizzi, Phys.\ Rev.\ A \textbf{95}, 052124 (2017).
\doi{10.1103/PhysRevA.95.052124}
\bibitem{SantosGonzalo1999} E.~Santos and I.~Gonzalo, Europhys.\ Lett.\ \textbf{45}, 418 (1999).
\doi{10.1209/epl/i1999-00182-9}
\bibitem{MV2020} C.~Marletto and V.~Vedral, Phys.\ Rev.\ Lett.\ \textbf{125}, 040401 (2020).
\doi{10.1103/PhysRevLett.125.040401}
\bibitem{Saldanha2021} P.~L.~Saldanha, Found.\ Phys.\ \textbf{51}, 6 (2021).
\doi{10.1007/s10701-021-00414-3}
\bibitem{Gao2025} S.~Gao, Phys.\ Rev.\ Lett.\ \textbf{135}, 098901 (2025).
\doi{10.1103/v117-v5wn}
\bibitem{Gao2026} S.~Gao, ``Half Gauge-Dependent, Half Gauge-Invariant: The
Aharonov-Bohm Effect Reconsidered,'' PhilSci Archive 27699 (2026).
\url{https://philsci-archive.pitt.edu/27699/}
\bibitem{Unveiling} M.~Wakamatsu, ``Unveiling the role of vector potential in the
Aharonov--Bohm effect,'' Symmetry \textbf{17}, 935 (2025).
\doi{10.3390/sym17060935}
\end{thebibliography}
\end{document}